\documentclass[twocolumn,aps,floatfix,citeautoscript,prl,superscriptaddress,10pt,cite]{revtex4-2} %
\usepackage{siunitx}
\usepackage{graphicx}
\usepackage{bm}
\usepackage{color}
\usepackage{amsmath}
\usepackage{bbold}
\usepackage[caption=false,labelformat=empty,position=top,font=bf]{subfig}

\usepackage{xcolor}
\usepackage[colorlinks=true,linkcolor=blue,urlcolor=blue,citecolor=blue]{hyperref}
\definecolor{colorali}{RGB}{120,60,180}

\begin{document}

%% ------------------------- TITLE -------------------------
\title{Enhancement of exchange interactions and spin-driven polarization \\at iodine vacancies in monolayer NiI$_2$}

\author{Ali Ghojavand}
\email{ali.ghojavand@uantwerpen.be}
\affiliation{COMMIT, Department of Physics, University of Antwerp, Groenenborgerlaan 171, B-2020 Antwerp, Belgium}
\affiliation{Physique Th\'eorique des Mat\'eriaux, Q-MAT, Universit\'e de Li\`ege, B-4000 Sart-Tilman, Belgium}

\author{Eric Bousquet}
\affiliation{Physique Th\'eorique des Mat\'eriaux, Q-MAT, Universit\'e de Li\`ege, B-4000 Sart-Tilman, Belgium}

\author{Cem Sevik}
\affiliation{COMMIT, Department of Physics, University of Antwerp, Groenenborgerlaan 171, B-2020 Antwerp, Belgium}

\author{Milorad V. Milo\v{s}evi\'c}
\email{milorad.milosevic@uantwerpen.be}
\affiliation{COMMIT, Department of Physics, University of Antwerp, Groenenborgerlaan 171, B-2020 Antwerp, Belgium}

\date{\today}

\begin{abstract}
Type-II multiferroics, in which ferroelectricity is driven by spin order, offer intrinsically strong magnetoelectric coupling but suffer from a weak electric polarization. Using monolayer NiI$_2$ as a model system, we show that native iodine vacancies can overcome this limitation. Combining first-principles calculations with an extended spin Hamiltonian, we find that an iodine vacancy pulls Ni $e_g$ states into the band gap, boosting the neighboring exchange fifteenfold and switching on Dzyaloshinskii--Moriya interactions forbidden in the pristine lattice. This local reconstruction triples the spin-induced polarization at the vacancy. Remarkably, this atomic-scale amplification persists at the macroscopic scale, where raising the vacancy concentration from 0.15\% to 1.4\% enhances the net polarization by 44\%, establishing the vacancy density as a control parameter for engineering 2D multiferroics.
\end{abstract}

\maketitle

%% ==================== INTRODUCTION ====================
\textit{Introduction}---Point defects, zero-dimensional deviations from the ideal lattice whose abundance is set by formation energies and growth conditions~\cite{lin2016defect,jiang2019defect}, were once regarded as unavoidable imperfections but are now among the most versatile knobs for engineering two-dimensional (2D) materials~\cite{lin2016defect,liang2021defect,jiang2019defect,komsa2012two,hong2015exploring,zhou2013intrinsic}. This is also true for intrinsically magnetic atomically thin materials~\cite{huang2017layer,gong2017discovery,burch2018magnetism,gong2019two,gibertini2019magnetic}, where e.g. first-principles calculations showed that native defects in monolayer CrI$_3$ locally modify the magnetic moments and Heisenberg exchange couplings~\cite{pizzochero2020atomic,pressler2023magnetic}. Vacancies, i.e., missing atoms, offer the most direct way to alter the local electronic and magnetic environment and can even induce magnetism in nonmagnetic 2D materials, as Mo vacancies do in Mo$_{4/3}$B$_2$ nanosheets~\cite{zhang2025vacancies}.

Beyond magnetism, vacancies can also induce electric polarization, opening a route toward vacancy-engineered multiferroicity. Surface iodine vacancies in monolayer CrI$_3$ were predicted to enhance the intrinsic ferromagnetism while inducing a switchable out-of-plane polarization, so that both orders coexist in the same monolayer~\cite{zhao2018surface}. Anion vacancies were later predicted to produce similar behavior in several MX$_2$ monolayers, while also modifying their exchange interactions, magnetic anisotropy, and Curie temperature~\cite{li2022modulated}.
%%%%%%%%%%%%%%%%%%%%%%%

Such a defect control is particularly compelling in type-II multiferroics, where the polarization originates directly from a noncollinear spin texture and is therefore intimately linked to the magnetic interactions~\cite{katsura2005spin,mostovoy2006ferroelectricity,cheong2007multiferroics,tokura2014multiferroics,xiang2011general,kimura2003magnetic,fiebig2016evolution,sergienko2006role,ni2021giant}. 
Monolayer NiI$_2$ is a particularly relevant platform, as its spin-driven multiferroicity has been experimentally established~\cite{song2022evidence,amini2024atomic,wang2024orientation,kurumaji2013magnetoelectric}. Its multiferroic state arises from a spin spiral stabilized by the competition between ferromagnetic (FM) first nearest-neighbor (1NN) and antiferromagnetic (AFM) third nearest-neighbor (3NN) exchange interactions~\cite{amoroso2020spontaneous,fumega2022microscopic,ju2021possible}. 
Moreover, spin--orbit coupling (SOC) has been shown to be essential for the polarization of NiI$_2$, pointing to a relativistic microscopic origin and thereby excluding a purely exchange-striction mechanism, which does not rely on SOC~\cite{fumega2022microscopic,picozzi2007dual}. 
Despite this intrinsic coupling, NiI$_2$ exhibits only a weak polarization ($P \approx 200$~$\mu\mathrm{C}/\mathrm{m}^{2}$)~\cite{amini2024atomic,ghojavand2026magnetoelectric}. Strain engineering can tune its magnetic interactions and magnetoelectric response, but yields only a modest enhancement and acts globally on the lattice~\cite{ghojavand2024strain,ni2025plane,ghojavand2026magnetoelectric}, whereas vacancies act locally. Iodine vacancies are promising because they are native to NiI$_2$, have been observed as stable, isolated centers in epitaxial monolayers~\cite{amini2024atomic,wang2024orientation,wang2026atomic}, and their concentration can be tuned through growth and annealing conditions~\cite{lin2016defect,komsa2012two}. Yet how a single iodine vacancy (V$_\mathrm{I}$) reshapes the frustrated exchange interactions, and thereby the spin-induced polarization, remains an open question.

In this Letter, we address this challenge and detail the effect of V$_\mathrm{I}$ on the magnetic and magnetoelectric properties of monolayer NiI$_2$. The vacancy strongly renormalizes nearby isotropic exchange, enhancing it by over an order of magnitude, and activates a Dzyaloshinskii--Moriya interaction (DMI) forbidden by pristine-lattice symmetry. Our orbital analysis attributes the exchange enhancement to the local reconstruction of the Ni $e_g$ states, while the DMI arises from the breaking of the inversion-symmetry. Since the electric polarization originates from the spin--orbit-coupled magnetoelectric tensor associated with each bond, the vacancy-induced enhancement of this coupling leads to a pronounced increase in local polarization, which rapidly decays away from the defect. That said, we further demonstrate that the macroscopic polarization can be systematically enhanced by tuning the iodine-vacancy concentration, establishing vacancy concentration as a very effective route to control the magnetoelectric response of a 2D multiferroic.

\begin{figure}
\includegraphics[width=\columnwidth]{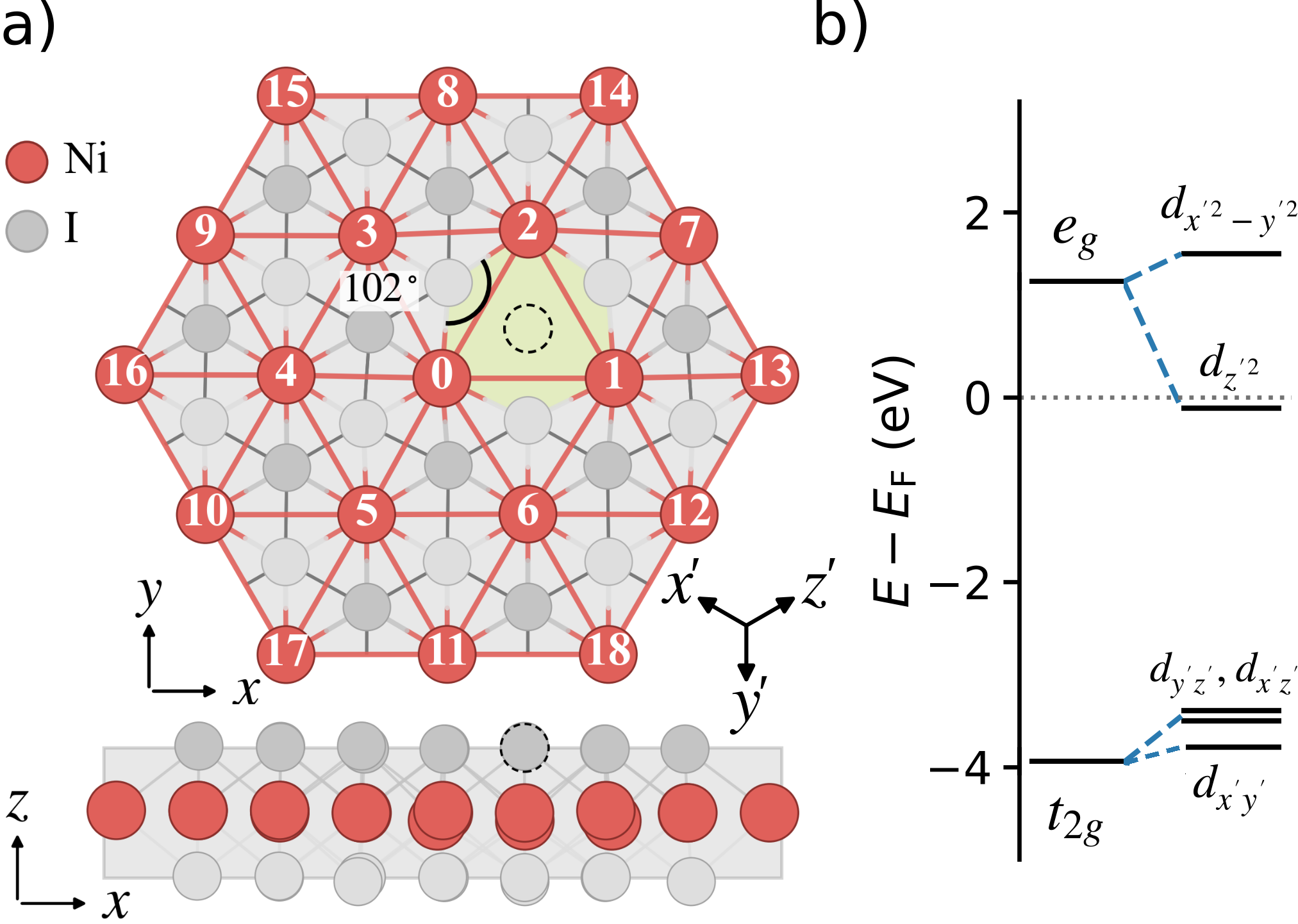}
\caption{(a)~Top and side views of the relaxed NiI$_2$ monolayer with an iodine vacancy $\mathrm{V_I}$ (dashed circle). Ni atoms (red) are numbered $0$--$18$ to label the 1NN to 3NN shells, and I atoms are shown in gray. $\mathrm{V_I}$ leaves Ni$_0$, Ni$_1$ and Ni$_2$ undercoordinated (shaded region) and opens the Ni--I--Ni angle at the remaining bridge from $90^\circ$ to $\sim102^\circ$. Both the global frame $(x,y,z)$ and the local octahedral frame $(x',y',z')$, with axes along the Ni--I bonds, are shown. (b)~Minority-spin $d$-level scheme of Ni$_1$ in the pristine layer (left) and with $\mathrm{V_I}$ (right), obtained from the band centres of the projected density of states (see Supplemental Material~\cite{supplm} for further details).}
\label{fig:structure}
\end{figure}

%%%%%%%%%%%%%%%%%%%%%%%%%%%%%%%%%%%%%%%

\textit{Structure and electronic properties}---Monolayer NiI$_2$ ($P\bar{3}m1$, $a=3.96$~\AA~\cite{fumega2022microscopic,song2022evidence,amoroso2020spontaneous,ghojavand2024strain}) hosts magnetic Ni$^{2+}$ ions ($S=1$) on a triangular lattice of edge-sharing octahedra, with each nearest-neighbour Ni--Ni pair bridged by two iodine ligands at $90^\circ$. Figure~\ref{fig:structure}(a) shows how this local geometry changes when one iodine atom is removed from a $5\times5\times1$ supercell. The vacancy leaves three fivefold-coordinated Ni atoms, Ni$_0$, Ni$_1$ and Ni$_2$, whose mutual bonds lose one iodine bridge and elongate from $3.96$ to $4.21$~\AA, opening the Ni--I--Ni angle at the remaining bridge to $\sim102^\circ$. Their bonds to sixfold-coordinated neighbours, in contrast, either contract to $3.85$~\AA\ or stay at $3.96$~\AA.

The vacancy also reshapes the electronic structure of these three Ni atoms, summarized in Figure~\ref{fig:structure}(b) in the local octahedral frame $(x',y',z')$ of Figure~\ref{fig:structure}(a). Pristine NiI$_2$ is a semiconductor~\cite{gorkan2023skyrmion,riedl2022microscopic}, and its octahedral crystal field splits the Ni~$3d$ levels into $t_{2g}$ and $e_g$ manifolds. For Ni$^{2+}$ ($d^8$), all majority-spin states and the minority-spin $t_{2g}$ states are occupied, whereas the two empty minority-spin $e_g$ states form the conduction-band bottom and give rise to the $S=1$ moment. Since the $e_g$ orbitals point along the Ni--I bonds, they are much more sensitive to the missing ligand than the $t_{2g}$ orbitals. With V$_\mathrm{I}$, the $e_g$ pair therefore splits strongly and brings $d_{z'^2}$ close to $E_\mathrm{F}$, while the $t_{2g}$ levels split only weakly. The projected density of states, provided in the Supplemental Material~\cite{supplm} together with the band structure, shows that these $e_g$ levels appear as sharp, almost purely minority-spin peaks localized on Ni$_0$, Ni$_1$ and Ni$_2$, while the host bands remain essentially unchanged. These defect states pin the Fermi level and reduce the band gap, and their partial occupation lowers the magnetic moment of Ni$_0$, Ni$_1$ and Ni$_2$ from $1.544$ to $1.393\,\mu_B$ ($\sim10\%$) without changing the $S=1$ state. A similar in-gap state has been reported for iodine vacancies in CrI$_3$~\cite{denis2026thesis}.

\begin{figure}[t]
  \centering
  \includegraphics[width=\columnwidth]{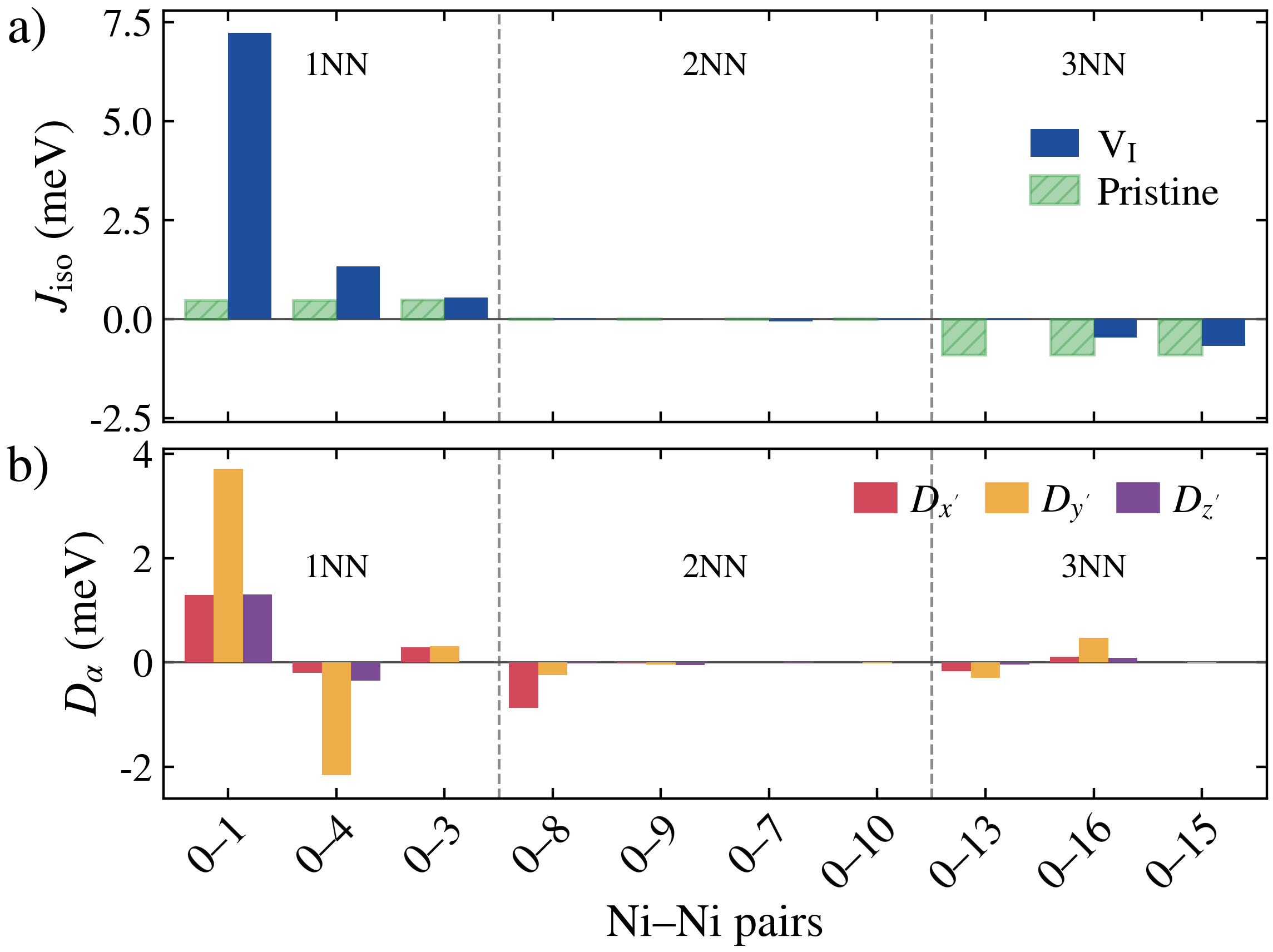}
  \caption{Bond-resolved magnetic interactions of NiI$_2$ without (pristine) and with a single iodine vacancy ($\mathrm{V_I}$). Ni atoms are labelled as in Figure~\ref{fig:structure}(a), and each label $0$--$n$ stands for a pair of mirror-equivalent bonds (0--1/0--2, 0--4/0--5, 0--3/0--6, 0--8/0--12, 0--9/0--11, 0--13/0--14, 0--16/0--17, 0--15/0--18). (a)~Isotropic exchange $J^{\mathrm{iso}}$ for the 1NN, 2NN and 3NN shells: $\mathrm{V_I}$ (solid) and pristine (hatched). (b)~Components of the Dzyaloshinskii--Moriya vector in the local octahedral frame of Figure~\ref{fig:structure}(a). The DMI vanishes in the pristine lattice, so only $\mathrm{V_I}$ case is shown.}
  \label{fig:jd}
\end{figure}

\begin{figure*}[t]
  \centering
  \includegraphics[width=\textwidth]{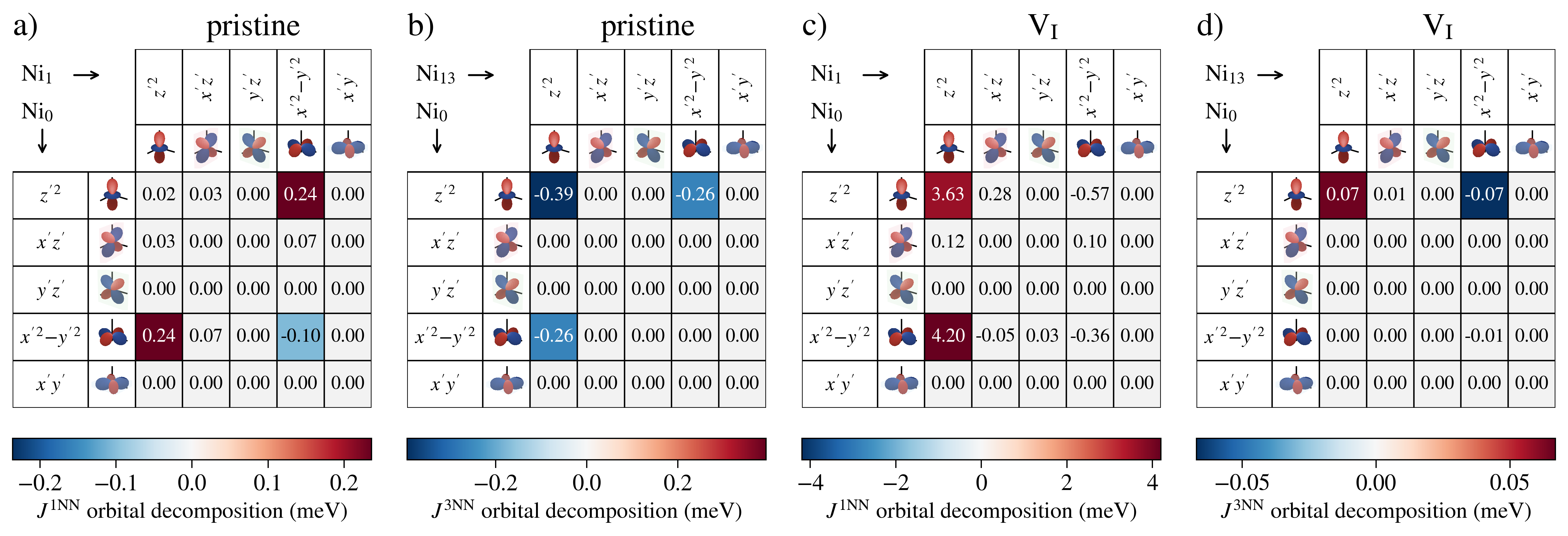}
  \caption{Orbital decomposition of the isotropic exchange (a,b)~$J^\mathrm{1NN}$ and $J^\mathrm{3NN}$ in pristine NiI$_2$, and (c,d)~the corresponding bonds adjacent to $\mathrm{V_I}$. Rows and columns are the $d$ orbitals of the two Ni atoms of each bond, in the local octahedral coordinate system $(x',y',z')$ defined in Figure~\ref{fig:structure}(a).  Red (blue) denotes FM (AFM) contributions, with intensity proportional to magnitude and a separate color scale for each panel. The negligible 2NN contributions to $J^{\mathrm{iso}}$ are provided in the Supplemental Material~\cite{supplm}.}
  \label{fig:orb}
\end{figure*}

\textit{Magnetic properties}---
We compare the exchange tensors of the pristine and defective NiI$_2$ monolayers, calculated with TB2J~\cite{he2021tb2j,liechtenstein1987local}, and show the bond-resolved isotropic exchange and DMI in Figure~\ref{fig:jd}. In the pristine monolayer, the isotropic exchange is FM for 1NN ($J^{1\mathrm{NN}}=0.48$~meV), negligible for 2NN ($0.01$~meV) and AFM for 3NN ($-0.90$~meV), in agreement with previous reports~\cite{riedl2022microscopic,ghojavand2024strain}. Downfolding the ligand contributions onto the Ni sublattice raises $J^{1\mathrm{NN}}$ fourfold to $2.12$~meV but leaves $J^{3\mathrm{NN}}$ unchanged, which shows the strong ligand-mediated character of the $\sim90^\circ$ Ni--I--Ni pathway. The orbital decomposition in Figure~\ref{fig:orb}(a,b) shows that both $J^{1\mathrm{NN}}$ and $J^{3\mathrm{NN}}$ arise mainly from $e_g$--$e_g$ channels~\cite{vsabani2025beyond}, dominated by $d_{x'^2-y'^2}$--$d_{z'^2}$ for 1NN and $d_{z'^2}$--$d_{z'^2}$ for 3NN.

The iodine vacancy changes this picture drastically. It breaks inversion symmetry but preserves a threefold axis through the vacancy and three vertical mirror planes, each containing the vacancy and one undercoordinated Ni. The mirror plane through Ni$_0$ exchanges Ni$_1$ and Ni$_2$, so the bonds 0--1 and 0--2 have equal exchange, and so do 0--4 and 0--5, and 0--3 and 0--6, which is why Figure~\ref{fig:jd} shows one value for each pair. The strongest enhancement occurs on the three bonds of the undercoordinated Ni$_0$--Ni$_1$--Ni$_2$ triangle, which the threefold axis makes equivalent. Each of these bonds has lost one of its two iodine bridges, and the vacancy pulls $d_{z'^2}$ toward $E_\mathrm{F}$ and partially fills it, so that an orbital that contributes only $0.02$~meV to the pristine 1NN exchange becomes exchange-active on both Ni atoms, as the orbital decomposition of $J_{01}^{1\mathrm{NN}}$ in Figure~\ref{fig:orb}(c) confirms. Two FM channels involving $d_{z'^2}$ dominate, $d_{z'^2}$--$d_{z'^2}$ ($3.63$~meV) and $d_{x'^2-y'^2}(\mathrm{Ni}_0)$--$d_{z'^2}(\mathrm{Ni}_1)$ ($4.20$~meV), whereas the reverse cross term, $d_{z'^2}(\mathrm{Ni}_0)$--$d_{x'^2-y'^2}(\mathrm{Ni}_1)$, is small and AFM ($-0.57$~meV). The two cross terms, identical in the pristine lattice, thus differ because of the asymmetric ligand environment created by the vacancy. Together with the remaining channels, they give $J_{01}^{1\mathrm{NN}}\approx7.2$~meV, about $15$ times the pristine value.
Away from the missing bridge the enhancement is much weaker, only $\approx1.3$~meV for the contracted bonds 0--4 and 0--5, which keep both iodine bridges, and $\approx0.5$~meV for the nearly undistorted bonds 0--3 and 0--6, close to the pristine value.

The longer-range exchanges respond differently. The 2NN bonds comprise four symmetry-inequivalent types and the 3NN bonds three equivalent pairs, and the 2NN exchange remains negligible ($\leq0.06$~meV), consistent with the absence of an efficient $e_g$--$e_g$ pathway~\cite{vsabani2025beyond}. In contrast, the AFM 3NN exchange is strongly suppressed for the defect-adjacent bond 0--13/0--14, from $-0.90$ to $-0.02$~meV, and reduced to $-0.68$ and $-0.47$~meV for 0--15/0--18 and 0--16/0--17, respectively. For 0--13/0--14, the $d_{z'^2}$--$d_{z'^2}$ term changes sign (from $-0.39$ to $+0.07$~meV) and the cross-orbital terms become inequivalent. Disrupting the super-superexchange pathway, which in pristine NiI$_2$ involves both iodine bridges~\cite{vsabani2025beyond}, thus leads to near cancellation of the remaining contributions rather than a uniform reduction. Orbital decompositions of the other bonds are given in the Supplemental Material~\cite{supplm}.

In addition, with spin--orbit coupling, this broken inversion symmetry induces a finite DMI that is forbidden in the pristine lattice. Symmetry-related bonds have the same $|\vec{D}|$ but different vector orientations. As shown in Figure~\ref{fig:jd}(b), $|\vec{D}|$ is largest on the bridge-deficient triangle bonds, $4.1$--$4.2$~meV, more than half of $J_{01}^{1\mathrm{NN}}$. It follows the distortion within the 1NN shell, decreasing to $\approx2.2$~meV for the contracted bonds 0--4 and 0--5 and to $\approx0.4$~meV for the nearly undistorted bonds 0--3 and 0--6. Beyond 1NN the DMI does not exceed $0.9$~meV, remaining strongly localized at the vacancy. Its orbital decomposition, given in the Supplemental Material~\cite{supplm}, is dominated by the same vacancy-activated $e_g$ channels that enhance $J^{\mathrm{iso}}$. The symmetric anisotropic exchange $\mathcal{J}^{\mathrm{ani}}$, the remaining part of the exchange tensor, is only weakly affected by the V$_\mathrm{I}$. It stays close to its pristine values and is negligible compared to $J^{\mathrm{iso}}$ and the DMI (full exchange tensors are provided in the Supplemental Material~\cite{supplm}).

\begin{table}[t]
\centering
\caption{Frobenius norm $\lVert\mathcal{M}_{ij}\rVert_F$ of the bond magnetoelectric tensor (in $10^{-5}\,\mathrm{e}$\AA) and its enhancement factor relative to the pristine shell value, for the bonds of Ni$_0$ in the vacancy supercell. Pristine references:
$\lVert\mathcal{M}_1\rVert_F=138$, $\lVert\mathcal{M}_2\rVert_F=22$,
$\lVert\mathcal{M}_3\rVert_F=115$.}
\label{tab:me_norm}
\begin{tabular}{c c c | c c c | c c c}
\hline
\multicolumn{3}{c|}{1NN} & \multicolumn{3}{c|}{2NN} & \multicolumn{3}{c}{3NN}\\
bond & $\lVert\mathcal{M}\rVert_F$ & $\times$ &
bond & $\lVert\mathcal{M}\rVert_F$ & $\times$ &
bond & $\lVert\mathcal{M}\rVert_F$ & $\times$ \\
\hline
0--1 & 2905 & 21.1 & 0--7 & 22 & 1.0 & 0--13 & 127 & 1.1 \\
0--2 & 2913 & 21.2 & 0--8 & 147 & 6.7 & 0--14 & 127 & 1.1 \\
0--3 & 176 & 1.3 & 0--9 & 87 & 4.0 & 0--15 & 48 & 0.4 \\
0--4 & 389 & 2.8 & 0--10 & 21 & 1.0 & 0--16 & 229 & 2.0 \\
0--5 & 374 & 2.7 & 0--11 & 80 & 3.6 & 0--17 & 224 & 1.9 \\
0--6 & 177 & 1.3 & 0--12 & 136 & 6.2 & 0--18 & 63 & 0.6 \\
\hline
\end{tabular}
\end{table}

%%%%%%%%%%%%%%%%%%%%%%%%%

\textit{Electric polarization}---The bond-resolved magnetoelectric tensors $\mathcal{M}_{ij}$ were evaluated within the generalized spin-current (GSC) model~\cite{xiang2011general} for all Ni$_0$--Ni$_n$ pairs up to the 3NN shell, following the procedure described in the Supplemental Material~\cite{supplm}. Table~\ref{tab:me_norm} gives their Frobenius norms $\lVert\mathcal{M}_{ij}\rVert_F=(\sum_{\alpha\beta}|\mathcal{M}_{ij}^{\alpha\beta}|^2)^{1/2}$ with $\alpha,\beta\in\{x,y,z\}$, a rotation-invariant measure of the coupling strength of each bond. In pristine NiI$_2$, the 1NN and 3NN shells dominate~\cite{pan2026long,ghojavand2026magnetoelectric}. With V$_\mathrm{I}$, the norms follow the symmetry and the 1NN hierarchy of $J^{\mathrm{iso}}$ and $|\vec D|$, with the bonds 0--1/0--2, which lose an iodine bridge, enhanced 21-fold and the contracted bonds 0--4/0--5 and the nearly unperturbed bonds 0--3/0--6 enhanced only by factors of $2.7$--$2.8$ and $1.3$, respectively. In the 2NN shell, the enhancement is smaller and more selective, reaching factors of $6.2$--$6.7$ for 0--8/0--12 and $3.6$--$4.0$ for 0--9/0--11. In the 3NN shell, all norms remain within a factor of two of the pristine value. The enhancement is therefore highly localized on the bridge-deficient bonds of the triangle and decays rapidly with distance from the vacancy.

%%%%%%%%%%%%%%%%%%%%%%%%%%%%%%%%%%%%%%%%%%%%%%%%

This localized enhancement follows from the GSC model, in which each component of $\mathcal{M}_{ij}$ is obtained from the polarization change produced by noncollinear configurations of the spin pair $ij$~\cite{xiang2011general,xiang2012magnetic}. This change is driven by SOC, which makes the Ni($3d$)--I($5p$) hybridization depend on the relative spin orientation~\cite{katsura2005spin,pan2026long,xiang2011general}, and it grows when the hybridized states lie close in energy. The vacancy provides such states by pulling the $e_g$ orbitals of Ni$_0$, Ni$_1$ and Ni$_2$ into the gap, reducing the relevant energy separation from $\sim$1~eV to a few tenths of an eV in the same $e_g$ channels that dominate the exchange. The bonds 0--1/0--2 have these states at both ends and lose an iodine bridge, so they are enhanced the most, whereas bonds to sixfold-coordinated neighbours have only one end in the defect region and follow the local distortion. In the 2NN shell, the coupling is transmitted by the two nearest-neighbour Ni atoms shared by each bond, which for 0--8/0--12 include one undercoordinated atom with in-gap states, whereas for 0--9/0--11 both are sixfold-coordinated, so the enhancement is weaker. The 2NN mirror-plane bonds 0--7 and 0--10 keep their pristine norm (Table~\ref{tab:me_norm}), consistent with their negligible DMI. The 3NN bonds lie beyond the range of the in-gap states and keep their origin in long-range Ni--I$\cdots$I--Ni hopping~\cite{pan2026long}. Notably, 0--13/0--14 is essentially unchanged despite the near-complete suppression of its isotropic exchange, so its magnetoelectric response is not controlled by the vacancy-disrupted super-superexchange pathway.

\begin{figure}[t]
  \centering
  \includegraphics[width=\columnwidth]{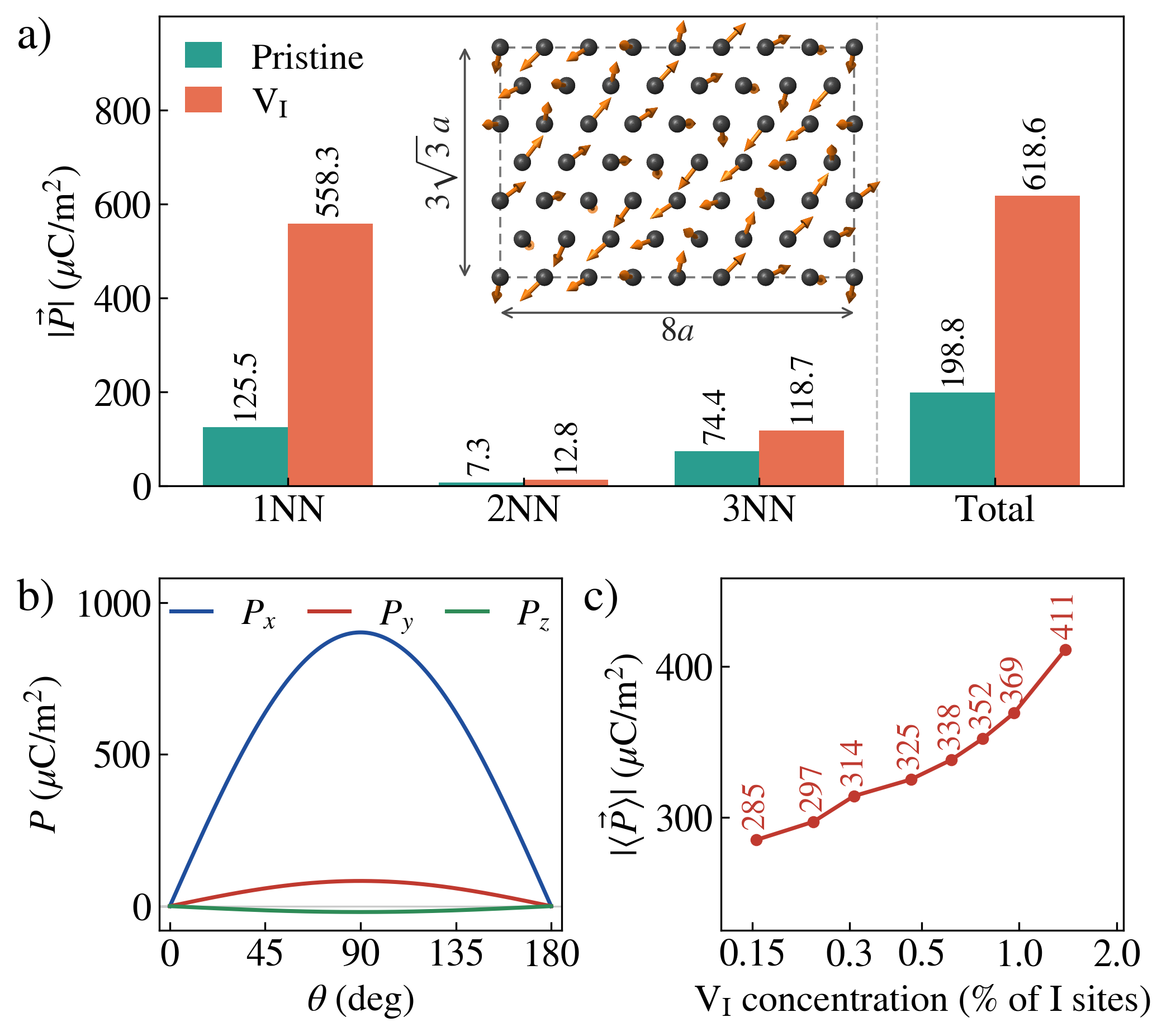}
  \caption{Spin-induced polarization of NiI$_2$. (a)~Magnitude of the 1NN, 2NN and 3NN contributions and of their vector sum (Total) for the pristine layer (green) and the layer with $\mathrm{V_I}$ (orange), for the spin texture in the inset ($8a\times3\sqrt{3}a$ supercell). Values are in $\mu$C/m$^2$, using the effective volume $\Omega=267.40$~\AA$^3$~\cite{gravzulis2009crystallography}. (b)~Polarization of the 1NN bond 0--1 versus the relative spin angle $\theta$, with $\vec S_0=(0,1,0)$ and $\vec S_1=(\sin\theta,\cos\theta,0)$. (c)~Average polarization $|\langle\vec P\rangle|$ of the $72\times72$ supercell versus $\mathrm{V_I}$ concentration, from Monte Carlo simulations~\cite{rezaei2022espins,swendsen1986replica}. Details are given in the Supplemental Material~\cite{supplm}.}
  \label{fig:pol}
\end{figure}

To quantify how the vacancy-enhanced $\mathcal{M}_{ij}$ translates into the spin-induced polarization, we first use the spin texture of the pristine monolayer, a single-$q$ spin spiral in a $8a\times3\sqrt{3}a$ supercell (see Figure~\ref{fig:pol}(a))~\cite{ghojavand2026magnetoelectric}. Fixing the texture isolates the effect of V$_\mathrm{I}$ on the magnetoelectric tensors alone. In pristine NiI$_2$, the 1NN ($126~\mu\mathrm{C}/\mathrm{m}^2$) and 3NN ($74~\mu\mathrm{C}/\mathrm{m}^2$) contributions are collinear and add almost fully, while the 2NN contribution is small ($7~\mu\mathrm{C}/\mathrm{m}^2$), yielding a total of $199~\mu\mathrm{C}/\mathrm{m}^2$, in agreement with previous studies~\cite{pan2026long,amini2024atomic,ghojavand2026magnetoelectric}. The V$_\mathrm{I}$ raises the 1NN contribution to $559~\mu\mathrm{C}/\mathrm{m}^2$ ($\times4.4$), dominated by bonds 0--1 and 0--2, and the 3NN contribution to $119~\mu\mathrm{C}/\mathrm{m}^2$ ($\times1.6$), while the six 2NN dipoles largely cancel ($13~\mu\mathrm{C}/\mathrm{m}^2$). The total reaches $619~\mu\mathrm{C}/\mathrm{m}^2$, a $3.1$-fold enhancement, below the sum of the shell magnitudes ($691~\mu\mathrm{C}/\mathrm{m}^2$) because the 1NN and 3NN contributions are no longer collinear.

To understand how the vacancy modifies the spin texture itself, and how this affects the polarization enhancement, we obtained the spin texture from Monte Carlo simulations~\cite{rezaei2022espins,swendsen1986replica} with the spin Hamiltonian of the defective system (see details in the Supplemental Material~\cite{supplm}). Near the vacancy, the enhanced FM $J_{01}^{\mathrm{1NN}}$ favors parallel spins, while the comparably large DMI cants them.  The resulting spin texture therefore differs from the pristine spiral only near the vacancy, where the spins of Ni$_0$, Ni$_1$ and Ni$_2$ become nearly parallel. This reduces the 1NN contribution of Ni$_0$ from $559$ to $349~\mu\mathrm{C}/\mathrm{m}^2$, since parallel spins give a small $\vec{S}_i\times\vec{S}_j$ on the bonds with the largest tensors. With the 2NN and 3NN contributions rising to $66$ and $145~\mu\mathrm{C}/\mathrm{m}^2$, the total remains $\approx550~\mu\mathrm{C}/\mathrm{m}^2$, still $\approx2.8$ times the pristine value. To further illustrate this sensitivity to the local spin geometry, Figure~\ref{fig:pol}(b) shows the polarization of bond 0--1 versus the angle $\theta$ between its spins, which varies continuously in magnitude and direction, so that even a small rotation of one spin near the vacancy can substantially change the local polarization.

%%%%%%%%%%%%%%%%%%%%%%%%%%%%%%%%%%%%%%%%%%%%%%%%%

To examine how this local enhancement manifests macroscopically, we performed Monte Carlo simulations~\cite{rezaei2022espins,swendsen1986replica} on a $72\times72\times1$ supercell with distributed vacancies and evaluated the net polarization $\langle\vec P\rangle$ of the resulting spin textures. As shown in Figure~\ref{fig:pol}(c), $|\langle\vec P\rangle|$ grows steadily from $285$ to $411~\mu\mathrm{C}/\mathrm{m}^2$ as the vacancy concentration increases from $0.15$ to $1.4\,\%$, a $44\,\%$ gain with no sign of saturation. This gain is smaller than the local enhancement, as only the dipole components aligned with the pristine polarization add up. The vacancy concentration thus provides a practical handle for tuning the polarization of 2D multiferroics.
%%%%%%%%%%%%%%%%%%%%%%%%%%%%%%%%%%%%%%%%%%%%%%%%%%%%%%%%%

To summarize, a single iodine vacancy acts as an atomic-scale magnetoelectric amplifier in monolayer NiI$_2$. By pulling the minority-spin $e_g$ states of the three undercoordinated Ni atoms into the band gap, the vacancy enhances the adjacent 1NN exchange from $0.48$ to $7.2$~meV and activates DMI of up to $4.2$~meV that is forbidden in the pristine lattice. The same electronic reconstruction enhances the bond magnetoelectric tensors up to 21-fold and raises the local spin-driven polarization from $199$ to $619~\mu\mathrm{C}/\mathrm{m}^2$, an enhancement that persists for spins relaxed around the defect. At finite concentrations it translates into a $44\,\%$ increase of the macroscopic polarization. Since iodine vacancies are native to NiI$_2$ and their density can be controlled through growth, annealing, and irradiation~\cite{amini2024atomic,wang2024orientation,wang2026atomic,lin2016defect,jiang2019defect,komsa2012two}, our results establish vacancy engineering as a highly potent route to tailor the magnetoelectric response of 2D multiferroics.

\textit{Acknowledgments}---
This research was supported by the Excellence of Science program (EOS ``ShapeME'', No. 40007525) funded by the FWO and F.R.S.-FNRS. E.~Bousquet and A.~Ghojavand thank the Consortium des \'Equipements de Calcul Intensif (C\'ECI), funded by the F.R.S.-FNRS under Grant No. 2.5020.11 and the Tier-1 Lucia supercomputer of the Walloon Region, infrastructure funded by the Walloon Region under grant agreement No. 1910247. A.~Ghojavand is grateful to X.~He for useful comments and discussions.

\bibliography{references}

@article{gong2017discovery,
  title={Discovery of intrinsic ferromagnetism in two-dimensional van der Waals crystals},
  author={Gong, Cheng and Li, Lin and Li, Zhenglu and others},
  journal={Nature},
  volume={546},
  number={7657},
  pages={265--269},
  year={2017},
  publisher={Nature Publishing Group UK London}
}

@article{huang2017layer,
  title={Layer-dependent ferromagnetism in a van der Waals crystal down to the monolayer limit},
  author={Huang, Bevin and Clark, Genevieve and Navarro-Moratalla, Efr{\'e}n and others},
  journal={Nature},
  volume={546},
  number={7657},
  pages={270--273},
  year={2017},
  publisher={Nature Publishing Group UK London}
}

@article{lin2016defect,
  title={Defect engineering of two-dimensional transition metal dichalcogenides},
  author={Lin, Zhong and Carvalho, Bruno R and Kahn, Ethan and others},
  journal={2D Materials},
  volume={3},
  number={2},
  pages={022002},
  year={2016},
  publisher={IOP Publishing}
}

@article{jiang2019defect,
  title={Defect engineering in 2D materials: precise manipulation and improved functionalities},
  author={Jiang, Jie and Xu, Tao and Lu, Junpeng and others},
  journal={Research},
  year={2019},
  publisher={AAAS}
}

@article{liang2021defect,
  title={Defect engineering of two-dimensional transition-metal dichalcogenides: applications, challenges, and opportunities},
  author={Liang, Qijie and Zhang, Qian and Zhao, Xiaoxu and others},
  journal={ACS nano},
  volume={15},
  number={2},
  pages={2165--2181},
  year={2021},
  publisher={ACS Publications}
}

@article{hong2015exploring,
  title={Exploring atomic defects in molybdenum disulphide monolayers},
  author={Hong, Jinhua and Hu, Zhixin and Probert, Matt and others},
  journal={Nature communications},
  volume={6},
  number={1},
  pages={6293},
  year={2015},
  publisher={Nature Publishing Group UK London}
}

@article{komsa2012two,
  title={Two-Dimensional Transition Metal Dichalcogenides under Electron Irradiation: Defect Production and Doping},
  author={Komsa, Hannu-Pekka and Kotakoski, Jani and Kurasch, Simon and others},
  journal={Physical review letters},
  volume={109},
  number={3},
  pages={035503},
  year={2012},
  publisher={APS}
}

@article{zhang2025vacancies,
  title={Vacancies Engineering in Molybdenum Boride MBene Nanosheets to Activate Room-Temperature Ferromagnetism},
  author={Zhang, Liangzhu and Xing, Shucheng and He, Tian and others},
  journal={Advanced Materials},
  volume={37},
  number={1},
  pages={2411765},
  year={2025},
  publisher={Wiley Online Library}
}

@article{pizzochero2020atomic,
  title={Atomic-scale defects in the two-dimensional ferromagnet CrI$_3$ from first principles},
  author={Pizzochero, Michele},
  journal={Journal of Physics D: Applied Physics},
  volume={53},
  number={24},
  pages={244003},
  year={2020},
  publisher={IOP Publishing}
}

@article{zhao2018surface,
  title={Surface vacancy-induced switchable electric polarization and enhanced ferromagnetism in monolayer metal trihalides},
  author={Zhao, Yinghe and Lin, Lingfang and Zhou, Qionghua and others},
  journal={Nano letters},
  volume={18},
  number={5},
  pages={2943--2949},
  year={2018},
  publisher={ACS Publications}
}

@article{li2022modulated,
  title={Modulated ferromagnetism and electric polarization induced by surface vacancy in MX2 monolayers},
  author={Li, Yiyao and Legut, Dominik and Liu, Xiaopeng and others},
  journal={The Journal of Physical Chemistry C},
  volume={126},
  number={20},
  pages={8817--8825},
  year={2022},
  publisher={ACS Publications}
}

@article{pressler2023magnetic,
  title={Magnetic amplification at Yb$^{3+}$ “designer defects” in the van der Waals Ferromagnet CrI$_3$},
  author={Pressler, Kimo and Snoeren, Thom J and Walsh, Kelly M and others},
  journal={Nano Letters},
  volume={23},
  number={4},
  pages={1320--1326},
  year={2023},
  publisher={ACS Publications}
}

@article{katsura2005spin,
  title={Spin current and magnetoelectric effect in noncollinear magnets},
  author={Katsura, Hosho and Nagaosa, Naoto and Balatsky, Alexander V},
  journal={Physical review letters},
  volume={95},
  number={5},
  pages={057205},
  year={2005},
  publisher={APS}
}

@article{mostovoy2006ferroelectricity,
  title={Ferroelectricity in spiral magnets},
  author={Mostovoy, Maxim},
  journal={Physical review letters},
  volume={96},
  number={6},
  pages={067601},
  year={2006},
  publisher={APS}
}

@article{cheong2007multiferroics,
  title={Multiferroics: a magnetic twist for ferroelectricity},
  author={Cheong, Sang-Wook and Mostovoy, Maxim},
  journal={Nature materials},
  volume={6},
  number={1},
  pages={13--20},
  year={2007},
  publisher={Nature Publishing Group UK London}
}

@article{tokura2014multiferroics,
  title={Multiferroics of spin origin},
  author={Tokura, Yoshinori and Seki, Shinichiro and Nagaosa, Naoto},
  journal={Reports on Progress in Physics},
  volume={77},
  number={7},
  pages={076501},
  year={2014},
  publisher={IOP Publishing}
}

@article{xiang2011general,
  title={General theory for the ferroelectric polarization induced by spin-spiral order},
  author={Xiang, HJ and Kan, EJ and Zhang, Yuemei and others},
  journal={Physical review letters},
  volume={107},
  number={15},
  pages={157202},
  year={2011},
  publisher={APS}
}

@article{picozzi2007dual,
  title={Dual nature of improper ferroelectricity in a magnetoelectric multiferroic},
  author={Picozzi, Silvia and Yamauchi, Kunihiko and Sanyal, Biplab and others},
  journal={Physical Review Letters},
  volume={99},
  number={22},
  pages={227201},
  year={2007},
  publisher={APS}
}

@article{kurumaji2013magnetoelectric,
  title={Magnetoelectric responses induced by domain rearrangement and spin structural change in triangular-lattice helimagnets NiI 2 and CoI 2},
  author={Kurumaji, T and Seki, S and Ishiwata, S and others},
  journal={Physical Review B—Condensed Matter and Materials Physics},
  volume={87},
  number={1},
  pages={014429},
  year={2013},
  publisher={APS}
}

@article{song2022evidence,
  title={Evidence for a single-layer van der Waals multiferroic},
  author={Song, Qian and Occhialini, Connor A and Erge{\c{c}}en, Emre and others},
  journal={Nature},
  volume={602},
  number={7898},
  pages={601--605},
  year={2022},
  publisher={Nature Publishing Group UK London}
}

@article{amini2024atomic,
  title={Atomic-scale visualization of multiferroicity in monolayer NiI$_2$},
  author={Amini, Mohammad and Fumega, Adolfo O and Gonz{\'a}lez-Herrero, H{\'e}ctor and others},
  journal={Advanced Materials},
  volume={36},
  number={18},
  pages={2311342},
  year={2024},
  publisher={Wiley Online Library}
}

@article{wang2024orientation,
  title={Orientation-selective spin-polarized edge states in monolayer NiI$_2$},
  author={Wang, Yu and Zhao, Xinlei and Yao, Li and others},
  journal={Nature Communications},
  volume={15},
  number={1},
  pages={10916},
  year={2024},
  publisher={Nature Publishing Group UK London}
}

@article{ju2021possible,
  title={Possible persistence of multiferroic order down to bilayer limit of van der Waals material NiI$_2$},
  author={Ju, Hwiin and Lee, Youjin and Kim, Kwang-Tak and others},
  journal={Nano letters},
  volume={21},
  number={12},
  pages={5126--5132},
  year={2021},
  publisher={ACS Publications}
}

@article{pan2026long,
  title={Long-range magnetoelectricity in type-II multiferroic NiI$_2$},
  author={Pan, Weiyi and Chen, Zefeng and Jiang, Tianxing and others},
  journal={Proceedings of the National Academy of Sciences},
  volume={123},
  number={30},
  pages={e2530708123},
  year={2026},
  publisher={National Academy of Sciences}
}

@article{ni2021giant,
  title={Giant biquadratic exchange in 2D magnets and its role in stabilizing ferromagnetism of NiCl$_2$ monolayers},
  author={Ni, JY and Li, XY and Amoroso, Danila and others},
  journal={Physical Review Letters},
  volume={127},
  number={24},
  pages={247204},
  year={2021},
  publisher={APS}
}

@article{ghojavand2024strain,
  title={Strain-tunable magnetic and magnonic states in Ni-dihalide monolayers},
  author={Ghojavand, Ali and Soenen, Maarten and Rezaei, Nafise and others},
  journal={Physical Review Materials},
  volume={8},
  number={11},
  pages={114401},
  year={2024},
  publisher={APS}
}

@article{ghojavand2026magnetoelectric,
  title={Strain-tuned magnetoelectric properties of monolayer NiX 2 (X= I, Br): A first-principles analysis},
  author={Ghojavand, Ali and Sevik, Cem and Milo{\v{s}}evi{\'c}, Milorad V},
  journal={Physical Review Materials},
  volume={10},
  number={4},
  pages={044402},
  year={2026},
  publisher={APS}
}

@article{ni2025plane,
  title={In-plane strain tuning multiferroicity in monolayer van der Waals NiI$_2$},
  author={Ni, Xiao-sheng and Yao, Dao-Xin and Cao, Kun},
  journal={Journal of Magnetism and Magnetic Materials},
  volume={613},
  pages={172661},
  year={2025},
  publisher={Elsevier}
}

@article{amoroso2020spontaneous,
  title={Spontaneous skyrmionic lattice from anisotropic symmetric exchange in a Ni-halide monolayer},
  author={Amoroso, Danila and Barone, Paolo and Picozzi, Silvia},
  journal={Nature Communications},
  volume={11},
  number={1},
  pages={5784},
  year={2020},
  publisher={Nature Publishing Group UK London}
}

@article{fumega2022microscopic,
  title={Microscopic origin of multiferroic order in monolayer NiI$_2$},
  author={Fumega, Adolfo O and Lado, JL},
  journal={2D Materials},
  volume={9},
  number={2},
  pages={025010},
  year={2022},
  publisher={IOP Publishing}
}

@article{he2021tb2j,
  title={TB2J: A python package for computing magnetic interaction parameters},
  author={He, Xu and Helbig, Nicole and Verstraete, Matthieu J and others},
  journal={Computer Physics Communications},
  volume={264},
  pages={107938},
  year={2021},
  publisher={Elsevier}
}

@article{xiang2012magnetic,
  title={Magnetic properties and energy-mapping analysis},
  author={Xiang, Hongjun and Lee, Changhoon and Koo, Hyun-Joo and others},
  journal={Dalton Transactions},
  volume={42},
  number={4},
  pages={823--853},
  year={2012},
  publisher={The Royal Society of Chemistry}
}

@article{wang2026atomic,
  title={Atomic imaging of 2D transition metal diiodides},
  author={Wang, Wendong and Tainton, Gareth R and Clark, Nicholas J and others},
  journal={ACS nano},
  volume={20},
  number={3},
  pages={2997--3007},
  year={2026},
  publisher={ACS Publications}
}

@article{riedl2022microscopic,
  title={Microscopic origin of magnetism in monolayer 3 d transition metal dihalides},
  author={Riedl, Kira and Amoroso, Danila and Backes, Steffen and others},
  journal={Physical Review B},
  volume={106},
  number={3},
  pages={035156},
  year={2022},
  publisher={APS}
}

@phdthesis{denis2026thesis,
  author  = {{\v{S}}abani, Denis},
  title   = {Origin of magnetic interactions in two-dimensional materials},
  school  = {University of Antwerp, Faculty of Science},
  address = {Antwerp},
  year    = {2026},
  type    = {Doctoral thesis},
  pages   = {232}
}

@article{vsabani2025beyond,
  title={Beyond orbitally resolved magnetic exchange in CrI 3 and NiI 2},
  author={{\v{S}}abani, Denis and Bacaksiz, C and Milo{\v{s}}evi{\'c}, Milorad V},
  journal={Physical Review Letters},
  volume={135},
  number={3},
  pages={036704},
  year={2025},
  publisher={APS}
}

@article{gravzulis2009crystallography,
  title={Crystallography Open Database--an open-access collection of crystal structures},
  author={Gra{\v{z}}ulis, Saulius and Chateigner, Daniel and Downs, Robert T and others},
  journal={Applied Crystallography},
  volume={42},
  number={4},
  pages={726--729},
  year={2009},
  publisher={International Union of Crystallography}
}

@article{swendsen1986replica,
  title={Replica Monte Carlo simulation of spin-glasses},
  author={Swendsen, Robert H and Wang, Jian-Sheng},
  journal={Physical review letters},
  volume={57},
  number={21},
  pages={2607},
  year={1986},
  publisher={APS}
}

@article{rezaei2022espins,
  title={ESpinS: A program for classical Monte-Carlo simulations of spin systems},
  author={Rezaei, Nafise and Alaei, Mojtaba and Akbarzadeh, Hadi},
  journal={Computational Materials Science},
  volume={202},
  pages={110947},
  year={2022},
  publisher={Elsevier}
}

@article{gorkan2023skyrmion,
  title={Skyrmion formation in Ni-based Janus dihalide monolayers: Interplay between magnetic frustration and Dzyaloshinskii-Moriya interaction},
  author={Gorkan, Taylan and Das, Jyotirish and Kapeghian, Jesse and Akram, Muhammad and Barth, Johannes V and Tongay, Sefaattin and Akturk, Ethem and Erten, Onur and Botana, Antia S},
  journal={Physical Review Materials},
  volume={7},
  number={5},
  pages={054006},
  year={2023},
  publisher={APS}
}

@article{burch2018magnetism,
  title={Magnetism in two-dimensional van der Waals materials},
  author={Burch, Kenneth S and Mandrus, David and Park, Je-Geun},
  journal={Nature},
  volume={563},
  number={7729},
  pages={47--52},
  year={2018},
  publisher={Nature Publishing Group UK, London}
}

@article{gong2019two,
  title={Two-dimensional magnetic crystals and emergent heterostructure devices},
  author={Gong, Cheng and Zhang, Xiang},
  journal={Science},
  volume={363},
  number={6428},
  pages={eaav4450},
  year={2019},
  publisher={American Association for the Advancement of Science}
}

@article{gibertini2019magnetic,
  title={Magnetic 2D materials and heterostructures},
  author={Gibertini, Magnetic and Koperski, Maciej and Morpurgo, Alberto F and Novoselov, Konstantin S},
  journal={Nature nanotechnology},
  volume={14},
  number={5},
  pages={408--419},
  year={2019},
  publisher={Nature Publishing Group UK, London}
}

@article{zhou2013intrinsic,
  title={Intrinsic structural defects in monolayer molybdenum disulfide},
  author={Zhou, Wu and Zou, Xiaolong and Najmaei, Sina and Liu, Zheng and Shi, Yumeng and Kong, Jing and Lou, Jun and Ajayan, Pulickel M and Yakobson, Boris I and Idrobo, Juan-Carlos},
  journal={Nano letters},
  volume={13},
  number={6},
  pages={2615--2622},
  year={2013},
  publisher={ACS Publications}
}

@article{kimura2003magnetic,
  title={Magnetic control of ferroelectric polarization},
  author={Kimura, Tsuyoshi and Goto, T and Shintani, H and Ishizaka, K and Arima, T-h and Tokura, Y},
  journal={nature},
  volume={426},
  number={6962},
  pages={55--58},
  year={2003},
  publisher={Nature Publishing Group UK, London}
}

@article{fiebig2016evolution,
  title={The evolution of multiferroics},
  author={Fiebig, Manfred and Lottermoser, Thomas and Meier, Dennis and Trassin, Morgan},
  journal={Nature Reviews Materials},
  volume={1},
  number={8},
  pages={16046},
  year={2016},
  publisher={Nature Publishing Group}
}

@article{sergienko2006role,
  title={Role of the Dzyaloshinskii-Moriya interaction in multiferroic perovskites},
  author={Sergienko, Ivan A and Dagotto, E},
  journal={Physical Review B—Condensed Matter and Materials Physics},
  volume={73},
  number={9},
  pages={094434},
  year={2006},
  publisher={APS}
}

@article{liechtenstein1987local,
  title={Local spin density functional approach to the theory of exchange interactions in ferromagnetic metals and alloys},
  author={Liechtenstein, A Il and Katsnelson, MI and Antropov, VP and Gubanov, VA},
  journal={Journal of Magnetism and Magnetic Materials},
  volume={67},
  number={1},
  pages={65--74},
  year={1987},
  publisher={Elsevier}
}

@unpublished{supplm,
  note = {See Supplemental Material at [URL will be inserted by publisher] for additional computational details, the band structures and projected densities of states, the full exchange and magnetoelectric tensors, the orbital decompositions of the exchange, and the spin textures and polarization maps of the defective supercells.}
}

\end{document}